\documentclass[twocolumn,aps,prd,groupedaddress,floatfix,longbibliography]{revtex4-2}
\usepackage{amssymb,amsmath}
\usepackage{graphicx}
\usepackage{bbm}
\usepackage{xcolor}
\xdefinecolor{mylinkcolor}{rgb}{0,0,0.5}
\usepackage[bookmarksnumbered, bookmarksopen, bookmarksopenlevel=2,breaklinks=true,colorlinks=true, filecolor=mylinkcolor,citecolor=mylinkcolor,linkcolor=mylinkcolor,urlcolor=mylinkcolor,menucolor=mylinkcolor]{hyperref}
\usepackage{orcidlink}
\usepackage{booktabs}
\usepackage{CJK}

\DeclareMathOperator{\Tr}{Tr}
\DeclareMathOperator{\eig}{eig}
\DeclareMathOperator{\Var}{Var}

\DeclareMathOperator{\E}{E}

\newcommand{\AIdf}{\hat{A}^{2}_{\mathrm{df},I}}
\newcommand{\AImv}{\hat{A}^{2}_{\mathrm{mv},I}}

\begin{document}
\begin{CJK*}{UTF8}{gbsn}
\title{Optimal Statistic for Searching for Alternative Polarizations in Pulsar Timing Arrays: Distribution and Significance}

\author{Yu Hu (胡宇)\orcidlink{0000-0003-0003-801X}}
\email{yuhu@yangtzeu.edu.cn}

\author{Ji-Ming Yu (俞继铭)\orcidlink{0000-0001-6319-0866}}
\email{jimingyu@yangtzeu.edu.cn}

\author{Cheng-Gang Shao (邵成刚)\orcidlink{0000-0003-0343-3250}}
\email{Contact author: cgshao@hust.edu.cn}
\affiliation{School of Physics and Optoelectronic Engineering, Yangtze University, Jingzhou 434023, People's Republic of China}

\begin{abstract}
Pulsar timing arrays are capable of detecting nanohertz stochastic gravitational-wave backgrounds (SGWBs) and offer a direct test of gravitational-wave polarizations beyond general relativity.
The spatial correlation patterns corresponding to these polarizations serve as the primary signature for identifying them within PTA data.
However, even disregarding the influence of noise, the measured correlation will deviate from theoretical curves due to the cosmic variance arising from the stochastic nature of the SGWB.
In this work, we investigate the significance of the frequentist approach to searching for alternative polarizations and the impact of cosmic variance upon it.
We first derived the single-component optimal statistics in the whitened frequency domain, encompassing both the standard estimator and the minimum-variance estimator that accounts for signal-induced cosmic variance. 
Since the OS estimators are quadratic forms in a zero-mean Gaussian vector, they follow exact generalized chi-square distributions under the null hypothesis, which determines the frequentist statistical significance for searching for alternative polarizations.
Its long tail implies that the significance associated with a high signal-to-noise ratio is overestimated when compared to a Gaussian distribution.
The same signal-to-noise ratio value for different polarizations corresponds to different levels of significance.
On the other hand, in the presence of a signal, the cosmic variance of the SGWB itself causes the chi-squared distribution of the statistic to be broader than expected.
To enable quantitative assessment of the significance of various polarizations within an SGWB signal, we formulate exact $p$-values, false alarm rates, and detection rates calibrated to each polarization.
\end{abstract}

\maketitle
\end{CJK*}

\section{Introduction}
\label{sec:introduction}

Pulsar timing arrays (PTAs) monitor the times of arrival (TOAs) of radio pulses
from numerous millisecond pulsars over decade-long baselines, forming a galactic-scale
gravitational-wave (GW) observatory in the nanohertz band.
By performing cross-correlation analysis on the timing residuals of distinct pulsar pairs, PTAs can identify a stochastic gravitational-wave background (SGWB) from intrinsic pulsar noise through
its characteristic spatial correlation pattern~\cite{1978SvA_PTA,1979ApJ_PTA_GW,1990ApJ_PTA}.
In general relativity, GWs possess only two transverse tensor polarizations, giving rise to the Hellings-Downs correlation curve~\cite{1983apj_HD_curve}. 
By contrast, general metric theories of gravity permit up to six polarization degrees of freedom: two transverse tensor modes ($\{+,\times\} \in \mathrm{T}$), two vector modes ($\{x,y\} \in \mathrm{V}$), one scalar transverse (breathing) mode ($\mathrm{B}$), and one scalar longitudinal mode ($\mathrm{L}$). 
Across PTA pulsar pairs, these four polarization modes produce distinct spatial correlation patterns, each characterized by a unique overlap reduction function (ORF)~\cite{2008ApJ_Lee_ORF_nonGR,2012prd_ORF_nonGR,2015prd_PTA_GWB_nonGR,
2022prd_ORF_PTA_series_nonGR,2022prd_PTA_ORF,2026PRD_ORF_Hu}. 
Therefore, detecting or constraining non-tensorial polarizations provides a sensitive probe of modified gravity in the nanohertz regime~\cite{2025llr_GR_GW}.

While Bayesian inference is widely used to obtain joint posterior distributions for the SGWB and noise parameters~\cite{2020ApJL_GWB_NG12, 2022mnras_GWB_IPTA, 2023ApJL_NG15_GWB, 2023ApJL_PPTA_GWB, 2023aa_EPTA_GWB, 2023raa_CPTA_GWB, 2018prl_constrain_nonGR_PTA_GWB, 2021ApJL_nonGR_GWB_NG12, 2021SCPMA_nonGR_GWB_NG12, 2022apj_constrain_nonGR_PTA_GWB, 2024PRD_nonGR_SGWB_NG15, 2024ApJL_ST_SGWB_NG15}, frequentist optimal statistic (OS) methods remain an important complement in PTA data analysis~\cite{2020ApJL_GWB_NG12, 2022mnras_GWB_IPTA, 2023ApJL_NG15_GWB, 2023aa_EPTA_GWB, 2021ApJL_nonGR_GWB_NG12, 2024ApJL_ST_SGWB_NG15,2025prd_optstat_Hu}. 
They provide computationally efficient estimates of the strain amplitude, enable rapid cross-validation across correlation templates, and form the standard basis for null-hypothesis significance testing. 
However, it was originally derived in the weak-signal approximation~\cite{2009PRD_PTA_GWB_OS, 2013_ApJ_NG5_GWB_OS, 2015PRD_PTA_GWB_OS}, and has been shown to maximize the deflection (signal-to-noise ratio)~\cite{2025PRD_p_OS_PTA}.
When the signal intensity is substantial, it is no longer strictly optimal, as the cosmic variance of the SGWB signal itself introduces non-negligible deviations~\cite{2023PRD_HD_var,2022JCAP_PTA_GWB_var,2024PRD_PTA_GWB_var,2025PRD_PTA_interfer_spatial,2026arX_cosmic_var_nonGR_PTA}.
By accounting for the covariance between the cross-correlations of different pulsar pairs used to construct the OS, a minimum-variance statistic could be formulated to reduce the impact of cosmic variance~\cite{2023PRD_HD_var_2,2025PRL_HD_var}.
Recent work has also examined how cosmic variance affects anisotropy searches in PTAs, showing that statistical inference remains consistent with isotropy even though individual realizations exhibit apparent anisotropies~\cite{2026PRL_cosmic_var_aniso}.

OS constructs an estimator of the strain amplitude of SGWB, the statistical significance of which is characterized by the SNR, defined as the ratio of the estimated amplitude to the uncertainty under the null hypothesis.
However, because the optimal statistic is a quadratic form in Gaussian timing residuals, its SNR follows a generalized chi-square distribution rather than a standard normal distribution, even under the pure-noise null hypothesis~\cite{2023PRD_distribute_OS_PTA}.
Therefore, the relationship between statistical significance and SNR requires recalibration.
For a given set of observational data, the false alarm rate can be approximately estimated by eliminating the inter-pulsar correlations induced by the SGWB using two methods: sky scrambling~\cite{2016PRD_PTA_sky_scramble} and phase shifting~\cite{2017PRD_PTA_OS_phase_shift}. 
In fact, by considering the exact generalized chi-squared distribution, the exact $p$-values can be calculated analytically~\cite{2025PRD_p_OS_PTA}.
Furthermore, in the presence of a signal, the broadening of the distribution of OS caused by cosmic variance may affect the detection rate and false alarm rate~\cite{2025arX_OS_robust}.
Because the null eigenvalue spectrum depends on the specific ORF template, identical SNR values for different polarizations generally correspond to different $p$-values and detection rates. 
A rigorous comparison across polarization modes thus demands the exact distribution of the estimators under both the null and signal-present hypotheses.

In this paper, we investigate the distribution and significance of the single-component OS for searching alternative polarizations in PTAs. 
Based on the NANOGrav 15-year (NG15) dataset, we calculate the distributions and statistical significance of the OS for various polarizations, with results validated through both theoretical analysis and numerical simulation.
In Sec.~\ref{sec:pta_modes}, we review the SGWB signal model. 
In Sec.~\ref{sec:optimal_stat}, we formulate both the standard and minimum-variance OS estimators in the whitened frequency domain and derive their pair-covariance structure. 
In Sec.~\ref{sec:distribution}, we derive the exact generalized chi-square distributions of individual pair correlations and the full estimators. 
In Sec.~\ref{sec:significance}, we define exact $p$-values, equivalent Gaussian significance, false alarm rate, and detection rate for each polarization mode. 
We summarize our conclusions in Sec.~\ref{sec:conclusion}, while Appendix~\ref{app:variance_decay} derives the asymptotic $T^{-1}$ variance scaling and Appendix~\ref{app:simulation} details our NG15-based mock data simulation pipeline.

\section{Stochastic Gravitational-Wave Background in Pulsar Timing Arrays}
\label{sec:pta_modes}

A PTA monitors the TOAs of pulses from a collection of millisecond pulsars over long baselines, effectively utilizing the Earth-pulsar lines of sight as the arms of a galactic-scale GW interferometer. 
As GWs traverse the Earth-pulsar paths, they perturb the pulse propagation times, leaving characteristic imprints on the timing residuals. 
By performing a cross-correlation analysis of the timing residuals from multiple pulsar pairs, one can extract the spatial correlation pattern of an SGWB from the intrinsic pulsar noise.
An SGWB with different polarizations will cause distinguishable spatial correlation patterns between pulsars.

Continuous timing observations of each pulsar yield a sequence of TOAs, from which timing residuals are obtained by subtracting a deterministic timing model. 
For the $a$-th pulsar, after fitting and removing the best-fit timing model, the vector containing $N_a$ timing residuals can be written as
\begin{equation}
    \mathbf{r}_a = \mathbf{s}_a + \mathbf{n}_a,
\end{equation}
where $\mathbf{s}_a$ denotes the stochastic signal induced by the SGWB and $\mathbf{n}_a$ represents the intrinsic pulsar noise. 
Specifically, the $i$-th residual at observation time $t_{a,i}$ is given by $r_{a,i} = t_{a,i}^{\mathrm{obs}} - t_{a,i}^{\mathrm{model}}$.

An SGWB with arbitrary polarizations induces a timing residual signal in pulsar $a$, expressed as
\begin{equation}
    s_a(t) = \int_{-\infty}^{\infty} df \int d^2\hat{n} \sum_p h_p(f,\hat{n}) R^p_a(f,\hat{n}) e^{2\pi i f t},
\end{equation}
where $R^p_a(f,\hat{n})$ is the antenna response function of pulsar $a$ to polarization $p$, and $h_p(f,\hat{n})$ is the Fourier amplitude of the $p$-th polarization propagating from direction $\hat{n}$ at frequency $f$.
For a stationary, isotropic, Gaussian, and unpolarized SGWB, the Fourier amplitudes satisfy the ensemble average
\begin{equation}\label{eq:hvar}
    \langle h_p(f,\hat{n}) h^*_{p'}(f',\hat{n}') \rangle
    = \frac{S^p_h(f)}{8\pi}\, \delta(f-f') \delta_{pp'}\, \delta^2(\hat{n},\hat{n}'),
\end{equation}
where the unpolarized condition implies $S^{+}_h = S^{\times}_h = S^{\mathrm{T}}_h/2$ and $S^{x}_h = S^{y}_h = S^{\mathrm{V}}_h/2$. 
Substituting Eq.~\eqref{eq:hvar} into the two-point correlation of the GW-induced residuals yields~\cite{2017lrr_detection_GWB}
\begin{equation}
    \langle s_a(t) s_b(t') \rangle
    = \frac{1}{2} \int_{-\infty}^{\infty} df\, e^{2\pi i f (t-t')} \sum_I \Gamma^I_{ab}(f) P_I(f),
    \label{eq:cross}
\end{equation}
where $I$ runs over $\{\mathrm{T}, \mathrm{V}, \mathrm{B}, \mathrm{L}\}$, and the one-sided timing-residual power spectral density (PSD) $P_I(f)$ is related to the strain PSD $S^I_h(f)$ by
\begin{equation}
    P_I(f) = \frac{S^I_h(f)}{12\pi^2 f^2}.
    \label{eq:PI}
\end{equation}
For a power-law SGWB, the timing-residual PSD takes the form
\begin{equation}
    P_I(f) = A_I^2 H_I(f), \qquad
    H_I(f) \equiv \frac{1}{12\pi^2 f^3} \left(\frac{f}{f_{\mathrm{yr}}}\right)^{3-\gamma_I},
    \label{eq:powerlaw}
\end{equation}
where $f_{\mathrm{yr}} = 1/\mathrm{yr}$ is the reference frequency, $A_I$ is the dimensionless strain amplitude at $f_{\mathrm{yr}}$, $\gamma_I$ is the spectral index, and $H_I(f)$ denotes the unit-amplitude spectral shape.

In general metric theories of gravity, the four independent ORFs are defined as
\begin{equation}
    \Gamma^I_{ab}(f)
    = \frac{3}{4\pi \Lambda^I} \int d^2\hat{n} \sum_{p \in I} R^p_a(f,\hat{n}) R^{p*}_b(f,\hat{n}),
    \label{eq:orfTT}
\end{equation}
where the prefactor $3$ normalizes the tensor autocorrelation to $\Gamma^{\mathrm{T}}_{aa}(f\to\infty) = 1$, and $\Lambda^I$ is the number of polarization modes in group $I$, with $\Lambda^{\mathrm{T}} = \Lambda^{\mathrm{V}} = 2$ and $\Lambda^{\mathrm{B}} = \Lambda^{\mathrm{L}} = 1$. 
Within the frequency band relevant to PTA data analysis, 
the ORFs for the $\mathrm{T}$ and $\mathrm{B}$ modes and for the $\mathrm{V}$ mode except at very small angular separations depend solely on the angular separation between the two pulsars. 
By contrast, the $\mathrm{L}$-mode ORF depends explicitly on both the GW frequency and the pulsar distances, and the $\mathrm{V}$-mode ORF also exhibits noticeable frequency dependence at very small angular separations. 
Therefore, any polarization analysis incorporating the $\mathrm{L}$ mode must retain the frequency-dependent ORF $\Gamma^I_{ab}(f)$ rather than treating it as a frequency-independent constant.

The likelihood function for a PTA containing an SGWB signal can be formulated based on the Gaussian distribution properties of the residual dataset.
Consider an array of $N_{\mathrm{psr}}$ pulsars indexed by $a, b, c, d, \dots$, where the $a$-th pulsar has timing residuals $\mathbf{r}_a \in \mathbb{R}^{N_a}$ and an intrinsic noise covariance matrix $\mathbf{P}_a \in \mathbb{R}^{N_a \times N_a}$.
Assuming that intrinsic noise is uncorrelated between distinct pulsars, the time-domain covariance between $\mathbf{r}_a$ and $\mathbf{r}_b$ is
\begin{equation}
    \boldsymbol\Sigma^{\mathrm{r}}_{ab} = \langle \mathbf{r}_a \mathbf{r}_b^T \rangle
    = \sum_I \mathbf{S}^I_{ab} + \delta_{ab} \mathbf{P}_a,
    \label{eq:Sigma}
\end{equation}
where $\mathbf{P}_a$ encompasses both white noise (EFAC, EQUAD, ECORR) and intrinsic red noise, appearing only in the autocorrelation blocks ($a=b$). 
The $N_a \times N_b$ signal covariance matrix $\mathbf{S}^I_{ab} = A_I^2 \tilde{\mathbf{S}}^I_{ab}$ captures the contribution of SGWB component $I$, with matrix elements
\begin{equation}
    S^I_{ab,ij} = \frac{1}{2} \int_{-\infty}^{\infty} df\, e^{2\pi i f (t_{a,i} - t_{b,j})} \Gamma^I_{ab}(f) P_I(f).
\end{equation}

In practical PTA analyses, the continuous frequency integral is approximated by a discrete sum over Fourier frequencies $f_k = k/T$ ($k = 1, \dots, N_f$), where $T$ is the total observation span. 
To project the residuals onto these $N_f$ frequency bins in a real-valued representation, we define the $N_a \times 2N_f$ Fourier design matrix $\mathbf{F}_a$ with elements
\begin{equation}
    [\mathbf{F}_a]_{i,2k-1} = \sin(2\pi f_k t_{a,i}), \qquad
    [\mathbf{F}_a]_{i,2k} = \cos(2\pi f_k t_{a,i}).
\end{equation}
Equivalently, one may also use the complex exponential representation, namely $[\mathbf{F}_a]_{ik} = e^{i 2\pi f_k t_{a,i}}$, with dimensions $N_a \times N_f$. 
In the real $2N_f$-dimensional Fourier basis, the signal covariance contribution from component $I$ takes the factorized form
\begin{equation}\label{eq:S_ab}
    \tilde{\mathbf{S}}^I_{ab} = \mathbf{F}_a \boldsymbol\phi^I_{ab} \mathbf{F}_b^T,
\end{equation}
where $\boldsymbol\phi^I_{ab}$ is a $2N_f \times 2N_f$ block-diagonal matrix across frequencies $f_k$. 
When $\Gamma^I_{ab}(f_k)$ is real, each $2\times 2$ frequency block is proportional to the identity, so $\boldsymbol\phi^I_{ab}$ is strictly diagonal with elements
\begin{equation}
    [\boldsymbol\phi^I_{ab}]_{2k-1,2k-1} = [\boldsymbol\phi^I_{ab}]_{2k,2k}
    = \frac{1}{12\pi^2 T f_k^3} \left(\frac{f_k}{f_{\mathrm{yr}}}\right)^{3-\gamma_I} \Gamma^I_{ab}(f_k).
    \label{eq:Sab}
\end{equation}
Note that because $\Gamma^I_{ab}(f_k)$ can in general be complex (most notably for the $\mathrm{L}$ mode), its imaginary part induces off-diagonal entries within each $2\times 2$ frequency block of $\boldsymbol\phi^I_{ab}$, satisfying $\boldsymbol\phi^I_{ba} = (\boldsymbol\phi^I_{ab})^T$. 
Neglecting these off-diagonal imaginary contributions leads to a slight signal loss for the $\mathrm{L}$ mode.

Concatenating all pulsar residuals into a single vector $\mathbf{r} = (\mathbf{r}_1^T, \dots, \mathbf{r}_{N_{\mathrm{psr}}}^T)^T$ of total length $N = \sum_a N_a$, the full PTA Gaussian likelihood is~\cite{2013PRD_Bayes_PTA,2014PRD_Gauss_PTA}
\begin{equation}
    p(\mathbf{r}|\boldsymbol\theta)
    = \frac{1}{\sqrt{|\det(2\pi\boldsymbol\Sigma^{\mathrm{r}})|}}
    \exp\left[-\frac{1}{2} \mathbf{r}^T (\boldsymbol\Sigma^{\mathrm{r}})^{-1} \mathbf{r}\right],
    \label{eq:like}
\end{equation}
where $\boldsymbol\Sigma^{\mathrm{r}}$ is the $N \times N$ block covariance matrix assembled from $\boldsymbol\Sigma^{\mathrm{r}}_{ab}$, and $\boldsymbol\theta$ denotes the full set of SGWB and noise parameters. 
This likelihood serves as the common starting point for both Bayesian inference and the frequentist optimal statistic.

\section{Optimal Statistic}
\label{sec:optimal_stat}
The optimal statistic is a frequentist-based estimator used to assess the amplitude of an SGWB signal within the PTA data in the weak-signal limit~\cite{2009PRD_PTA_GWB_OS, 2013_ApJ_NG5_GWB_OS, 2015PRD_PTA_GWB_OS}.
The initial point-estimate, single-component estimator was later extended to noise-marginalized statistic~\cite{2018PRD_marginaliz_OS_GWB}, simultaneous multiple-component estimation~\cite{2023PRD_MCOS_GWB} and frequency-dependent ORF correlation estimation~\cite{2025prd_optstat_Hu}.

The traditional OS estimator maximizes the deflection, namely the ratio of the estimated amplitude to its standard deviation under the null hypothesis, and is therefore referred to as DF-OS in the following text.
Accounting for the impact of cosmic variance, a minimum-variance cross-correlation statistic can be constructed in the frequency domain using the covariance between different pulsar-pair statistic~\cite{2023PRD_HD_var_2,2025PRL_HD_var}.
Following this line of thought, a minimum variance estimator can be constructed in actual OS analysis, which is referred to as MV-OS.
In this section, we will present both the DF-OS and MV-OS in the time domain and the equivalent whitened frequency domain, and derive their actual variances by accounting for the impact of cosmic variance.

\subsection{The Standard Deflection Optimal Statistic}
\label{subsec:df_os}

In the weak-signal limit, the SGWB signal variance is much smaller than the pulsar noise, i.e., $A_I^2 \tilde{\mathbf{S}}^I_{ab} \ll \mathbf{P}_a$. 
Writing $\mathbf{N} = \mathrm{diag}(\mathbf{P}_1, \dots, \mathbf{P}_{N_{\mathrm{psr}}})$ for the block-diagonal noise covariance and $\mathbf{S} = \sum_I \mathbf{S}^I$ for the signal covariance, we expand $(\boldsymbol\Sigma^{\mathrm{r}})^{-1}$ in powers of $\mathbf{S}$:
\begin{equation}
    \begin{aligned}
    (\boldsymbol\Sigma^{\mathrm{r}})^{-1}
    &= (\mathbf{N} + \mathbf{S})^{-1} \\
    &= \mathbf{N}^{-1} - \mathbf{N}^{-1}\mathbf{S}\mathbf{N}^{-1} + \mathbf{N}^{-1}\mathbf{S}\mathbf{N}^{-1}\mathbf{S}\mathbf{N}^{-1} - \cdots.
    \end{aligned}
    \label{eq:expand}
\end{equation}
Retaining terms up to first order in $A_I^2$ and excluding the autocorrelation blocks ($a=b$), the log-determinant variation $\Tr(\mathbf{N}^{-1}\mathbf{S})$ vanishes because the remaining signal matrix is purely block off-diagonal. 
Consequently, the log-likelihood ratio $\ln\Lambda = \ln p(\mathbf{r}|\boldsymbol\theta) - \ln p(\mathbf{r}|H_0)$ reduces to
\begin{equation}
    \ln\Lambda
    \simeq \sum_I A_I^2 \sum_{a<b} \mathbf{r}_a^T \mathbf{P}_a^{-1} \tilde{\mathbf{S}}^I_{ab} \mathbf{P}_b^{-1} \mathbf{r}_b.
    \label{eq:lnLambda}
\end{equation}
Omitting the autocorrelation blocks is essential in practice: they contain both signal and intrinsic noise, so any mismodeling of the pulsar red noise would severely bias the amplitude estimate. 
Restricting the estimator to cross-correlation pairs ($a < b$) ensures an unbiased and robust estimate of $A_I^2$.

When searching for a single polarization component $I$ in isolation, maximizing the SNR yields the standard optimal statistic (DF-OS), defined as the log-likelihood ratio divided by a normalization factor~\cite{2025PRD_p_OS_PTA}:
\begin{equation}\label{eq:OS}
    \hat{A}_I^2 = \frac{\sum_{a<b} \mathbf{r}_a^T \mathbf{P}_a^{-1} \tilde{\mathbf{S}}^I_{ab} \mathbf{P}_b^{-1} \mathbf{r}_b}{\sum_{a<b} \Tr\left(\mathbf{P}_a^{-1} \tilde{\mathbf{S}}^I_{ab} \mathbf{P}_b^{-1} \tilde{\mathbf{S}}^I_{ba}\right)},
\end{equation}
where the sum runs over all $N_P = \dfrac{N_{\mathrm{psr}}(N_{\mathrm{psr}}-1)}{2}$ distinct pulsar pairs.

Since $\tilde{\mathbf{S}}^I_{ab}$ in Eq.~\eqref{eq:S_ab} is factorized in the frequency domain via the design matrix, the expression of DF-OS in Eq.~\eqref{eq:OS} can be reformulated into equivalent frequency-domain expression.
To do so, we introduce the whitened frequency-domain residuals and Fisher-information matrices for each pulsar:
\begin{equation}
    \mathbf{X}_a = \mathbf{F}_a^T \mathbf{P}_a^{-1} \mathbf{r}_a, \qquad
    \mathbf{Z}_a = \mathbf{F}_a^T \mathbf{P}_a^{-1} \mathbf{F}_a.
    \label{eq:XZ}
\end{equation}
The $2N_f \times 2N_f$ covariance between $\mathbf{X}_a$ and $\mathbf{X}_b$ is then
\begin{equation}
    \boldsymbol\Sigma_{ab} = \langle \mathbf{X}_a \mathbf{X}_b^T \rangle
    = A_I^2 \mathbf{Z}_a \boldsymbol\phi^I_{ab} \mathbf{Z}_b + \delta_{ab} \mathbf{Z}_a.
    \label{eq:SigmaBlocks}
\end{equation}
For convenience in quadratic-form notation, the pair cross-correlation statistic in the numerator can be expressed directly in terms of $\mathbf{X}_a$ and $\mathbf{X}_b$ as
\begin{equation}
    \rho^I_{ab} = \mathbf{r}_a^T \mathbf{P}_a^{-1} \tilde{\mathbf{S}}^I_{ab} \mathbf{P}_b^{-1} \mathbf{r}_b
    = \mathbf{X}_a^T \boldsymbol\phi^I_{ab} \mathbf{X}_b.
    \label{eq:rhoX}
\end{equation}
Defining
\begin{equation}
    \begin{aligned}
    \mathbf{U}^I_{ab} &\equiv \mathbf{Z}_a \boldsymbol\phi^I_{ab}, \\
    B^I_{ab} &\equiv \Tr\left(\mathbf{U}^I_{ab} \mathbf{U}^I_{ba}\right)
    = \Tr\left(\mathbf{P}_a^{-1} \tilde{\mathbf{S}}^I_{ab} \mathbf{P}_b^{-1} \tilde{\mathbf{S}}^I_{ba}\right),
    \end{aligned}
    \label{eq:U}
\end{equation}
and collecting the pair statistics and normalizations into $N_P$-dimensional vectors $\boldsymbol\rho^I = \{\rho^I_{ab}\} \in \mathbb{R}^{N_P}$ and $\mathbf{B}^I = \{B^I_{ab}\} \in \mathbb{R}^{N_P}$, the standard optimal statistic (DF-OS) can be expressed by
\begin{equation}
    \AIdf = \frac{\mathbf{1}^T \boldsymbol\rho^I}{\mathbf{1}^T \mathbf{B}^I} = \frac{\mathbf{1}^T \boldsymbol\rho^I}{\mathcal{B}^I},
    \label{eq:df}
\end{equation}
where $\mathbf{1} \in \mathbb{R}^{N_P}$ is the all-ones vector and $\mathcal{B}^I \equiv \mathbf{1}^T \mathbf{B}^I = \sum_{a<b} B^I_{ab}$.
DF-OS is a uniform-weight statistic that accounts only for pulsar noise, and exhibits significant variance due to signal-induced covariance between different pulsar-pair correlations in $\boldsymbol\rho^I$.
The covariance between the correlations of these different pulsar pairs is precisely the source of cosmic variance~\cite{2026arX_cosmic_var_nonGR_PTA}.

Under the null hypothesis $H_0$ ($A_I = 0$), $\boldsymbol\Sigma^{H_0}_{ab} = \delta_{ab} \mathbf{Z}_a$. 
Distinct pulsar pairs are mutually uncorrelated, each with variance $\Var_{H_0}(\rho^I_{ab}) = B^I_{ab}$, so the null variance of $\AIdf$ is
\begin{equation}
    \sigma_{I,0}^2 = \frac{1}{\mathcal{B}^I} = \frac{1}{\sum_{a<b} B^I_{ab}}.
    \label{eq:dfvar0}
\end{equation}
The corresponding SNR is defined by normalizing with the null standard deviation:
\begin{equation}
    \mathrm{SNR}_I = \frac{\AIdf}{\sigma_{I,0}} = \frac{\mathbf{1}^T \boldsymbol\rho^I}{\sqrt{\mathcal{B}^I}}.
    \label{eq:snr}
\end{equation}
It should be noted that, although this definition of $\mathrm{SNR}_I$ is standard for hypothesis testing against $H_0$, it does not follow a standard normal distribution, and thus $\mathrm{SNR}_I = n$ cannot be equated with an $n\sigma$ Gaussian significance.

When a genuine SGWB signal is present, the variance of the DF-OS will exceed $\sigma_{I,0}^2$ due to the intrinsic stochastic fluctuations of the signal itself. 
Moreover, since different pulsar pairs sample the same specific SGWB realization, their cross-correlations $\rho^I_{ab}$ are no longer statistically independent. 
Even in the limit of infinitely many pulsar pairs, the estimator retains a nonzero intrinsic variance known as "cosmic variance." 
Naturally, as the observation duration increases, the total variance declines because the correlations over long time intervals, which contribute to the covariance for $\boldsymbol\rho^I$, continue to weaken.
However, this requires an observation time much longer than the period of the wave source: $fT\gg 1$.
In this case, the variance decreases linearly with the observation time.
See Appendix~\ref{app:variance_decay} for details.
This condition is easily met for ground-based laser interferometric gravitational-wave detectors.
However, for PTAs, the observation duration is often comparable to the period of the SGWB source.
Therefore, an accurate calculation of the variance must take into account the correlation of the signals.

Applying Wick's theorem to the zero-mean Gaussian vector $\mathbf{X}$, the covariance between $\rho^I_{ab}$ and $\rho^I_{cd}$ is
\begin{equation}
    \begin{aligned}
    C^I_{ab,cd}
    &= \left\langle \left(\rho^I_{ab} - \langle\rho^I_{ab}\rangle\right) \left(\rho^I_{cd} - \langle\rho^I_{cd}\rangle\right) \right\rangle \\
    &= \Tr\left[\boldsymbol\phi^I_{ab} \boldsymbol\Sigma_{bc} \boldsymbol\phi^I_{cd} \boldsymbol\Sigma_{da}\right]
    + \Tr\left[\boldsymbol\phi^I_{ab} \boldsymbol\Sigma_{bd} \boldsymbol\phi^I_{dc} \boldsymbol\Sigma_{ca}\right].
    \end{aligned}
    \label{eq:C}
\end{equation}
Substituting Eq.~\eqref{eq:SigmaBlocks} and expanding in powers of $A_I^2$ decomposes $\mathbf{C}^I$ into three contributions: an $A_I^0$ pure-noise term, an $A_I^2$ signal--noise cross term, and an $A_I^4$ signal-only cosmic-variance term. 
In the presence of a signal, the true variance of the DF-OS is
\begin{equation}
    \sigma_I^2 = \left\langle (\AIdf - A_I^2)^2 \right\rangle
    = \frac{\mathbf{1}^T \mathbf{C}^I \mathbf{1}}{\left(\mathbf{1}^T \mathbf{B}^I\right)^2}
    = \frac{\mathcal{C}^I}{\left(\mathcal{B}^I\right)^2},
    \label{eq:dfvar}
\end{equation}
where $\mathcal{C}^I \equiv \mathbf{1}^T \mathbf{C}^I \mathbf{1}=\sum_{ab,cd}C^I_{ab,cd}$. 
The excess over $\sigma_{I,0}^2$ originates from the $A_I^2$ and $A_I^4$ terms in $\mathbf{C}^I$.
Naturally, in the zero-signal limit, $\boldsymbol\Sigma^{H_0}_{ab} = \delta_{ab} \mathbf{Z}_a$ and the covariance for different pulsar-pair correlation in Eq.~\eqref{eq:C} reduces to
\begin{equation}
    C^{I,(0)}_{ab,cd} = \left(\delta_{ac}\delta_{bd} + \delta_{ad}\delta_{bc}\right) B^I_{ab},
    \label{eq:C0}
\end{equation}
which for ordered pairs ($a<b$, $c<d$) is simply the diagonal matrix $\mathbf{C}^{I,(0)} = \mathrm{diag}(\mathbf{B}^I)$.
Therefore, the variance will recover the null-signal limit in Eq.~\eqref{eq:dfvar0}.

\subsection{Minimum-Variance (MV) Estimator}
\label{subsec:mv_os}
\begin{figure*}   
    \centering
    \includegraphics[width=0.9\textwidth]{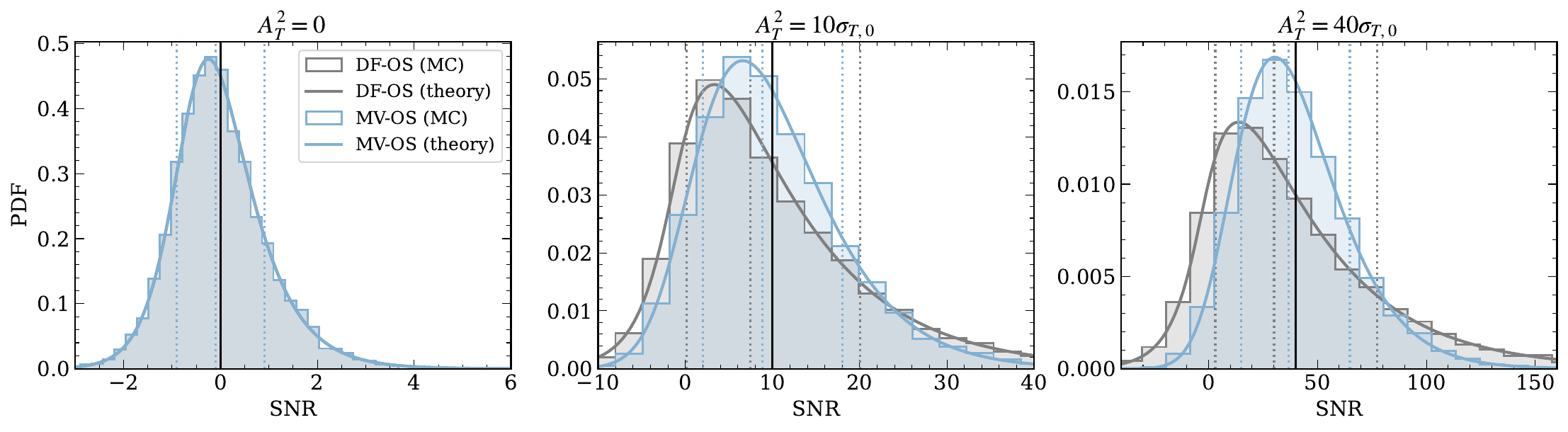}
    \caption{
    The distribution of the SNR for DF-OS and MV-OS at different signal intensities. 
    A Monte Carlo simulation of the SGWB with tensor polarization realizations was performed 10,000 times, and histograms were obtained using two OS estimators for three scenarios:$A_{\mathrm{T}}^2=0,10\sigma_{\mathrm{T},0},40\sigma_{\mathrm{T},0}$.
    The 0.16, 0.50, and 0.84 percentiles of the distribution are marked with dashed lines.
    The theoretical analytical curves for the generalized chi-squared distribution are represented by solid lines.
    }
    \label{fig:distribu_SNR}
\end{figure*}

To minimize the estimator variance in the presence of signal correlations while preserving unbiasedness, consider a general linear combination of pair statistics $\hat{A}_I^2 = \mathbf{w}^T \boldsymbol\rho^I$. 
The unbiased condition ($\langle \hat{A}_I^2 \rangle = A_I^2$) requires $\mathbf{w}^T \mathbf{B}^I = 1$, and we seek to minimize the variance $\mathbf{w}^T \mathbf{C}^I \mathbf{w}$ subject to this linear constraint. 
The solution to this constrained quadratic minimization is
\begin{equation}
    \mathbf{w}_{\mathrm{mv}} = \frac{(\mathbf{C}^I)^{-1} \mathbf{B}^I}{(\mathbf{B}^I)^T (\mathbf{C}^I)^{-1} \mathbf{B}^I}.
    \label{eq:wmv}
\end{equation}
The resulting MV-OS and its variance are
\begin{equation}
    \begin{aligned}
    \AImv &= \frac{(\mathbf{B}^I)^T (\mathbf{C}^I)^{-1} \boldsymbol\rho^I}{(\mathbf{B}^I)^T (\mathbf{C}^I)^{-1} \mathbf{B}^I}, \\
    \Var\left(\AImv\right) &= \frac{1}{(\mathbf{B}^I)^T (\mathbf{C}^I)^{-1} \mathbf{B}^I}.
    \end{aligned}
    \label{eq:mv}
\end{equation}

Since $\mathbf{w}_{\mathrm{mv}}$ depends explicitly on $\mathbf{C}^I(A_I^2)$ and thus on the unknown true amplitude $A_I^2$, an iterative solution is typically required in practice. 
In the weak-signal limit, $\mathbf{C}^I \simeq \mathrm{diag}(\mathbf{B}^I)$, so $(\mathbf{C}^I)^{-1}\mathbf{B}^I = \mathbf{1}$ and the MV estimator reduces identically to the DF estimator. 
When the signal is strong, $(\mathbf{C}^I)^{-1}$ reduces the weights assigned to pairs of pulsars that are highly correlated, thereby yielding a strictly smaller variance than DF-OS. 

Fig.~\ref{fig:distribu_SNR} shows the distribution for the SNR of DF-OS and MV-OS.
In the left subfigure, the distributions of the two estimators under a zero signal are identical, which is as expected.
In the middle and right subplots, as the signal intensity increases, the distribution of MV-OS narrows significantly compared to that of DF-OS, which indicates that MV-OS indeed reduces the variance of the estimator.

\section{Distribution of the Optimal Statistic}
\label{sec:distribution}

In this section, we derive the exact probability distributions of DF-OS and MV-OS. 
A key structural property is that every pair statistic $\rho^I_{ab}$ is a quadratic form in the zero-mean Gaussian vector $\mathbf{X}$.
Consequently, any linear combination of $\{\rho^I_{ab}\}$ remains a quadratic form in $\mathbf{X}$, whose exact distribution is completely determined by the eigenvalues of $\mathbf{M}\boldsymbol\Sigma$. 
Below, we review the properties of the generalized chi-square distribution and apply them to both individual pulsar pairs and the full optimal-statistic estimators under the null ($H_0$) and signal-present ($H_S$) hypotheses.

\subsection{Generalized Chi-Square Distribution}
\label{subsec:genchi}

Let $\mathbf{X} \sim \mathcal{N}(\mathbf{0}, \boldsymbol\Sigma)$ be a real zero-mean Gaussian random vector and $\mathbf{M}$ be a real symmetric matrix. 
Consider the quadratic form $Q = \mathbf{X}^T \mathbf{M} \mathbf{X}$. 
Its characteristic function is
\begin{equation}
    \begin{aligned}
    \varphi_Q(t)
    &= \E\left[e^{itQ}\right]
    = \det\left(\mathbf{I} - 2it \mathbf{M}\boldsymbol\Sigma\right)^{-1/2} \\
    &= \prod_j \left(1 - 2it \lambda_j\right)^{-1/2},
    \end{aligned}
    \label{eq:cf}
\end{equation}
where $\lambda_j = \eig(\mathbf{M}\boldsymbol\Sigma)$ are the eigenvalues of $\mathbf{M}\boldsymbol\Sigma$. 
Accordingly, $Q$ is distributed as a weighted sum of independent chi-square random variables with one degree of freedom:
\begin{equation}
    Q \sim \sum_j \lambda_j \chi^2_{1,j},
    \label{eq:genchi}
\end{equation}
known as the generalized chi-square distribution. 
Its first three cumulants are
\begin{equation}
    \begin{aligned}
    \langle Q \rangle &= \Tr(\mathbf{M}\boldsymbol\Sigma), \\
    \Var(Q) &= 2\Tr\left[(\mathbf{M}\boldsymbol\Sigma)^2\right], \\
    \kappa_3(Q) &= 8\Tr\left[(\mathbf{M}\boldsymbol\Sigma)^3\right].
    \end{aligned}
    \label{eq:moments}
\end{equation}
Because the eigenvalues $\lambda_j$ can be either positive or negative, the distribution of $Q$ need not be symmetric around its mean.
The skewness vanishes only when the nonzero eigenvalues occur in $\pm\lambda$ pairs. 

The probability density function (PDF) is obtained by Fourier inversion of the characteristic function:
\begin{equation}
    f_Q(x) = \frac{1}{\pi} \int_0^\infty \mathrm{Re}\left[ e^{-itx} \prod_j \left(1 - 2it\lambda_j\right)^{-1/2} \right] dt.
    \label{eq:density}
\end{equation}
In numerical applications, one first computes the eigenvalues $\lambda_j$ of $\mathbf{M}\boldsymbol\Sigma$, and then evaluates the cumulative distribution function (CDF) and tail probabilities via fast Fourier transform (FFT) or Imhof's numerical integration~\cite{Imhof1961}.

\subsection{Distribution of Pulsar-Pair Correlation}
\label{subsec:dist_rho}

For a single-pair cross-correlation $\rho^I_{ab} = \mathbf{X}_a^T \boldsymbol\phi^I_{ab} \mathbf{X}_b$ between pulsar pair $(a,b)$, grouping $(\mathbf{X}_a, \mathbf{X}_b)$ into a $4N_f$-dimensional Gaussian vector $\mathbf{X}_{ab}$ with block covariance
\begin{equation}
    \boldsymbol\Sigma_{(ab)} = \begin{pmatrix}
    \boldsymbol\Sigma_{aa} & \boldsymbol\Sigma_{ab} \\
    \boldsymbol\Sigma_{ba} & \boldsymbol\Sigma_{bb}
    \end{pmatrix},
\end{equation}
we define the symmetric matrix
\begin{equation}
    \mathbf{M}^I_{ab} = \frac{1}{2} \begin{pmatrix}
    \mathbf{0} & \boldsymbol\phi^I_{ab} \\
    \boldsymbol\phi^I_{ba} & \mathbf{0}
    \end{pmatrix},
    \label{eq:Mpair}
\end{equation}
so that $\rho^I_{ab} = \mathbf{X}_{ab}^T \mathbf{M}^I_{ab} \mathbf{X}_{ab}$. 
It follows immediately that
\begin{equation}
    \rho^I_{ab} \sim \sum_j \lambda_j \chi^2_{1,j}, \qquad
    \lambda_j = \eig\left(\mathbf{M}^I_{ab} \boldsymbol\Sigma_{(ab)}\right).
    \label{eq:rhopair}
\end{equation}
When the data contain only component $I$, its mean and variance are
\begin{equation}
    \begin{aligned}
    \langle \rho^I_{ab} \rangle &= \Tr\left(\mathbf{M}^I_{ab} \boldsymbol\Sigma_{(ab)}\right) = B^I_{ab} A_I^2, \\
    \Var(\rho^I_{ab}) &= 2\Tr\left[\left(\mathbf{M}^I_{ab} \boldsymbol\Sigma_{(ab)}\right)^2\right] = C^I_{ab,ab}.
    \end{aligned}
\end{equation}

Under the null hypothesis, $\boldsymbol\Sigma_{(ab)}^{H_0} = \mathrm{diag}(\mathbf{Z}_a, \mathbf{Z}_b)$, yielding
\begin{equation}
    \mathbf{M}^I_{ab} \boldsymbol\Sigma_{(ab)}^{H_0}
    = \frac{1}{2} \begin{pmatrix}
    \mathbf{0} & \boldsymbol\phi^I_{ab}\mathbf{Z}_b \\
    \boldsymbol\phi^I_{ba}\mathbf{Z}_a & \mathbf{0}
    \end{pmatrix}.
\end{equation}
Its square is block-diagonal with nonzero blocks $\frac{1}{4}\boldsymbol\phi^I_{ab}\mathbf{Z}_b\boldsymbol\phi^I_{ba}\mathbf{Z}_a$ and $\frac{1}{4}\boldsymbol\phi^I_{ba}\mathbf{Z}_a\boldsymbol\phi^I_{ab}\mathbf{Z}_b$, which share the same nonnegative eigenvalues $\mu_j/4$. Consequently, the eigenvalues of $\mathbf{M}^I_{ab} \boldsymbol\Sigma_{(ab)}^{H_0}$ occur strictly in $\pm \frac{1}{2}\sqrt{\mu_j}$ pairs, and
\begin{equation}
    \rho^I_{ab} \sim \frac{1}{2} \sum_j \sqrt{\mu_j} \left(u_j^2 - v_j^2\right),
    \label{eq:rholaplace}
\end{equation}
where $u_j, v_j \sim \mathcal{N}(0,1)$ are mutually independent standard normal variables. 
It exhibits exponential tails and a kurtosis of $9$, compared with $3$ for a Gaussian and $6$ for a Laplace distribution. 
Thus, $\rho^I_{ab}$ and its normalized counterpart are non-Gaussian: when a single eigenvalue $\mu_1$ dominates, $\rho^I_{ab}$ reduces to a rescaled variance-gamma distribution, which is strictly heavier-tailed.

\subsection{Distribution of the Optimal Statistic}
\label{subsec:dist_est}

Any weighted linear estimator $\hat{A}_I^2 = \sum_{a<b} w_{ab} \rho^I_{ab}$, including the two estimators in the previous section, can likewise be written as a quadratic form in the full stacked vector $\mathbf{X} = (\mathbf{X}_1^T, \dots, \mathbf{X}_{N_{\mathrm{psr}}}^T)^T$:
\begin{equation}
    \AIdf = \mathbf{X}^T \mathbf{M}^I_{\mathrm{df}} \mathbf{X}, \qquad
    \AImv = \mathbf{X}^T \mathbf{M}^I_{\mathrm{mv}} \mathbf{X},
\end{equation}
where $\mathbf{M}^I_{\mathrm{df}/\mathrm{mv}}$ is a symmetric matrix with $(a,b)$ off-diagonal block being $\frac{1}{2} w_{ab} \boldsymbol\phi^I_{ab}$. 
For the two estimators, the weights are
\begin{equation}
    \begin{aligned}
    w_{\mathrm{df},ab} &= \frac{1}{\mathcal{B}^I}, \\
    w_{\mathrm{mv},ab} &= \frac{\left[(\mathbf{C}^I)^{-1}\mathbf{B}^I\right]_{ab}}{(\mathbf{B}^I)^T (\mathbf{C}^I)^{-1} \mathbf{B}^I}.
    \end{aligned}
\end{equation}
Both estimators therefore follow generalized chi-square distributions:
\begin{equation}
    \hat{A}_I^2 \sim \sum_j \lambda_{I,j} \chi^2_{1,j}, \qquad
    \lambda_{I,j} = \eig\left(\mathbf{M}^I \boldsymbol\Sigma\right),
    \label{eq:est_genchi}
\end{equation}
where $\boldsymbol\Sigma$ is the full block covariance matrix of $\mathbf{X}$ with blocks $\boldsymbol\Sigma_{ab}$.

Under the null hypothesis $H_0$, $\boldsymbol\Sigma^{H_0} = \bigoplus_a \mathbf{Z}_a$ is block-diagonal. Because $\mathbf{M}^I$ has zeros on all diagonal blocks, the product $\mathbf{M}^I \boldsymbol\Sigma^{H_0}$ is purely block off-diagonal and hence traceless:
\begin{equation}
    \langle \hat{A}_I^2 \rangle_{H_0} = \Tr\left(\mathbf{M}^I \boldsymbol\Sigma^{H_0}\right) = 0.
    \label{eq:nullmean}
\end{equation}
This property is fundamental to null-hypothesis testing: under $H_0$, the expectation of the estimator is strictly zero for any spatial correlation template.

When a signal is present, the off-diagonal blocks $\boldsymbol\Sigma_{ab}$ are nonzero, yet $\hat{A}_I^2$ remains a quadratic form in $\mathbf{X}$ and still follows a generalized chi-square distribution centered on the true squared amplitude $A_I^2$, with variances
\begin{equation}
    \begin{aligned}
    \Var\left(\AIdf\right) &= 2\Tr\left[\left(\mathbf{M}^I_{\mathrm{df}} \boldsymbol\Sigma\right)^2\right]
    = \frac{\mathcal{C}^I}{\left(\mathcal{B}^I\right)^2}, \\
    \Var\left(\AImv\right) &= 2\Tr\left[\left(\mathbf{M}^I_{\mathrm{mv}} \boldsymbol\Sigma\right)^2\right]
    = \frac{1}{(\mathbf{B}^I)^T (\mathbf{C}^I)^{-1} \mathbf{B}^I}.
    \end{aligned}
\end{equation}
As the signal amplitude increases, both the mean and the eigenvalue spread grow, shifting the distribution rightward while broadening its width. 
Whereas DF and MV coincide at $A_I = 0$, for $A_I \neq 0$ the eigenvalue spectrum of $\mathbf{M}^I_{\mathrm{mv}}\boldsymbol\Sigma$ produces a smaller variance. 
In practice, $\mathbf{M}^I_{\mathrm{mv}}$ is constructed using $\mathbf{C}^I(\AIdf)$, and its distribution conditioned on those weights remains governed by the eigenvalues of $\mathbf{M}^I_{\mathrm{mv}}\boldsymbol\Sigma$.

The symmetry of the null distribution is governed by the topology of the pulsar-pair graph, in which each pulsar is a vertex and each cross-correlated pair $(a,b)$ is an edge on which $\mathbf{M}^I$ is nonzero. 
If this graph is bipartite, the eigenvalues of $\mathbf{M}^I \boldsymbol\Sigma^{H_0}$ occur in $\pm\lambda$ pairs and the null distribution is symmetric about zero. Otherwise, the eigenvalues are generally unpaired and the distribution is skewed.
Because the optimal statistic uses all $N_P$ pairs, for $N_{\mathrm{psr}} \ge 3$ the graph is a complete graph and is therefore non-bipartite. 
Consequently, the null distribution is asymmetric with skewness
\begin{equation}
    \gamma_1 = \frac{\kappa_3}{\Var^{3/2}}
    = \frac{8 \sum_j \lambda_{I,j}^3}{\left(2 \sum_j \lambda_{I,j}^2\right)^{3/2}}.
    \label{eq:skew}
\end{equation}
Thus, even though $\langle \hat{A}_I^2 \rangle_{H_0} = 0$, the median of the null distribution is shifted away from zero, and accurate $p$-values must be computed from the exact generalized chi-square distribution rather than a Gaussian approximation.

In both $H_0$ and $H_S$, the PDF is given by Eq.~\eqref{eq:density}, and the difference is reflected solely in the eigenvalue spectrum.
The generalized chi-square distribution curve obtained from theoretical calculations is in agreement with the Monte Carlo simulation results, as shown in Fig.~\ref{fig:distribu_SNR}.
The 0.16, 0.50, and 0.84 percentiles of the distribution are marked with dashed lines.
Due to a skewness greater than zero, the distributions all have long tails and the median is lower than the expected value.
This means that OS analysis is more likely to yield an underestimated result.
On the other hand, MV-OS does indeed reduce the variance of estimated value, resulting in a distribution more tightly concentrated around the expected value, particularly in scenarios with strong signals.
Table~\ref{tab:snr_stats} summarizes the statistics of the two estimators under different signal intensities.
Both variance and skewness of MV-OS are smaller.

\begin{table}[t]
\centering
\small
\caption{Summary statistics of the DF and MV estimators at different signal intensity levels.}
\label{tab:snr_stats}
\setlength{\tabcolsep}{5pt}
\begin{tabular}{@{}lcccccc@{}}
\hline\hline
$\mathrm{SNR}$ & \multicolumn{2}{c}{0} & \multicolumn{2}{c}{10} & \multicolumn{2}{c}{40} \\
\cmidrule(lr){2-3} \cmidrule(lr){4-5} \cmidrule(lr){6-7}
{} & DF & MV & DF & MV & DF & MV \\
\hline
mean     & $0.0$ & $0.0$ & $10.0$ & $10.0$ & $40.0$ & $40.0$ \\
s.d.     & $1.0$  & $1.0$  & $11.7$ & $8.5$  & $43.7$ & $26.1$ \\
skewness & $0.7$  & $0.7$  & $1.6$  & $0.9$  & $1.6$  & $0.8$  \\
\hline\hline
\end{tabular}
\end{table}

\section{Significance of Statistic}
\label{sec:significance}
\begin{figure*}   
    \centering
    \includegraphics[width=0.95\textwidth]{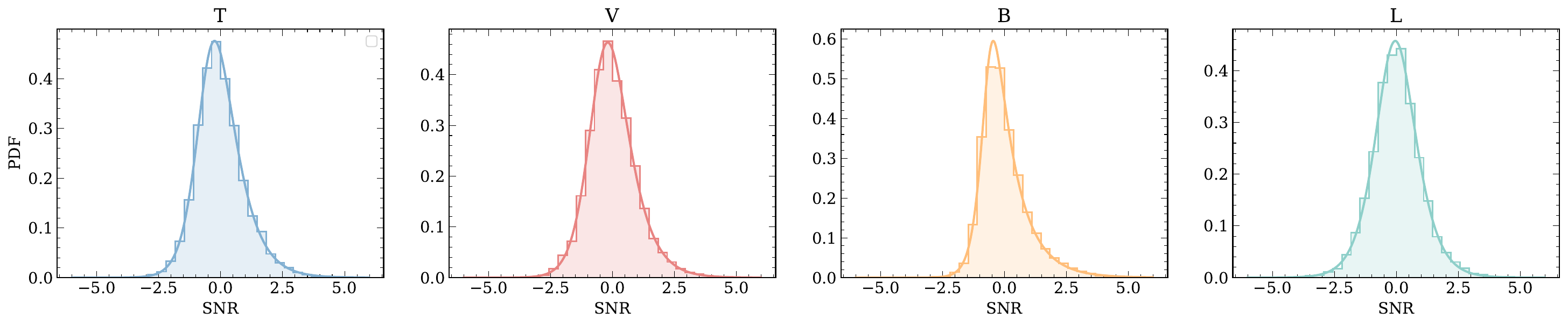}
    \caption{
    The distribution of the SNR under the null hypothesis for each polarization.
    }
    \label{fig:snr_null}
\end{figure*}

\begin{figure}   
    \centering
    \includegraphics[width=0.45\textwidth]{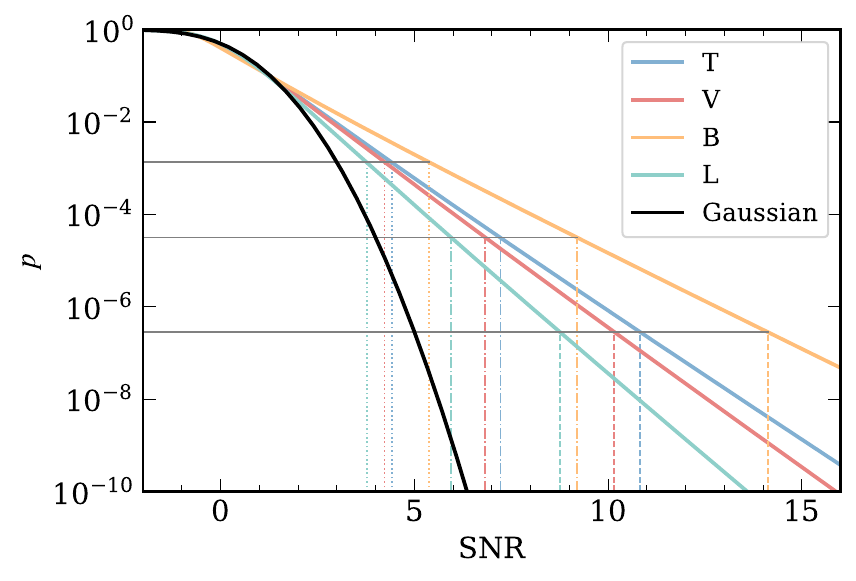}
    \caption{
    The $p$-values for the frequentist statistic used to search for each polarization within the NG15 dataset.
    The $p$-values corresponding to a standard Gaussian distribution are shown as a solid black line for comparison.
    The $p$-values for $3\sigma$, $4\sigma$ and $5\sigma$, linked to SNR of various polarizations, are also marked.
    }
    \label{fig:p_snr}
\end{figure}

Having established the exact distribution of the optimal statistic, we now turn to the primary question in a search: whether an SGWB signal is present in the data. 
The standard frequentist approach is a null-hypothesis test, assuming pure noise and quantifying how extreme the observed statistic is under that assumption. 
How to compare the significance of different polarizations is a critical issue in PTA data analysis. 
For each polarization, we use the SNR to calibrate the exact $p$-values and equivalent Gaussian significance, and further investigate the relationship between false alarm rate and detection rate.

Under the null hypothesis $H_0$, the data contain only uncorrelated pulsar noise, so $\boldsymbol\Sigma^{H_0}$ is block-diagonal. 
As shown in Eq.~\eqref{eq:nullmean}, $\langle \AIdf \rangle_{H_0} = 0$ for any polarization template, which establishes both the unbiasedness of the estimator and the validity of the null test.

The SNR is defined by normalizing the DF statistic with its null standard deviation.
Its distribution is obtained by dividing the distribution of the estimated values by a constant null standard deviation.
Because DF and MV share identical weights at $A_I = 0$, $\sigma_{I,0}$ is the common null standard deviation for both estimators.
Fig.~\ref{fig:snr_null} shows the distribution of the SNR under the null hypothesis for each polarization.
They all have long trailing tails to varying degrees.

Crucially, $\mathrm{SNR}_I$ is not a standard normal variable and it is merely a linear rescaling of the generalized chi-square variable $\AIdf$. 
Consequently, $\mathrm{SNR}_I = 3$ does not correspond to a $3\sigma$ Gaussian significance. 
The mapping between $\mathrm{SNR}_I$ and statistical significance is governed by the null eigenvalue spectrum $\{\lambda_{I,j}\}$ of $\mathbf{M}^I_{\mathrm{df}}\boldsymbol\Sigma^{H_0}$, which depends on the polarization template $I$. 
Because both $\sigma_{I,0}$ and $\{\lambda_{I,j}\}$ vary across polarization modes, identical SNR values for different modes correspond to different $p$-values. 
Any significance comparison across polarization modes must therefore convert $\mathrm{SNR}_I$ into an exact $p$-value or an equivalent Gaussian significance.

If $\mathrm{SNR}_I$ were mistakenly treated as a standard normal distribution, then the one-sided $p$-value at threshold $n$ would be $p_{\mathrm{Gauss}}(n) = 1 - \Phi(n)$, where $\Phi$ is the standard normal CDF, yielding $1.35 \times 10^{-3}$, $3.17 \times 10^{-5}$, and $2.87 \times 10^{-7}$ for $n = 3, 4,$ and $5$, respectively. 
The last one is generally considered to be what is required for detection.
In reality, the estimator follows a generalized chi-square distribution under $H_0$, so the exact one-sided $p$-value is given by its upper tail:
\begin{equation}
    p_I(n) = P\left(\hat{A}_I^2 > n\sigma_{I,0} \,\middle|\, H_0\right)
    = 1 - F_I\left(n\sigma_{I,0}; 0\right),
    \label{eq:pvalue}
\end{equation}
where $F_I(\hat{A}_I^2; 0)$ denotes the CDF of $\sum_j \lambda_{I,j} \chi^2_{1,j}$ under $H_0$.

In the large SNR regime, the exact $p$-value can differ substantially from $p_{\mathrm{Gauss}}(n)$, with the direction and magnitude of the discrepancy controlled by the eigenvalue spectrum. 
Fig.~\ref{fig:p_snr} shows the relationship between the $p$-value and the SNR under the null hypothesis for different polarizations.
Asymptotically, the upper tail decays exponentially, with the rate of decay determined by the largest positive eigenvalue:
\begin{equation}
    p_I(n) \sim \exp\left(-\frac{n\sigma_{I,0}}{2\lambda_{I,\max}}\right),
    \label{eq:tail}
\end{equation}
in stark contrast to the Gaussian tail $\exp(-n^2/2)$. 
In regions with a high SNR, the decay rates for the various polarization modes are lower than those of a Gaussian distribution. 
The longitudinal mode exhibits the fastest decay, the tensor and vector modes show comparable decay rates, and the breathing mode decays the most slowly.
Because an exponential tail decays much more slowly than a Gaussian tail at large $n$, the true significance corresponding to $n=5$ must be evaluated numerically for each polarization.

\begin{table}[t]
\centering
\small
\caption{SNRs required for each polarization to reach various confidence levels within the NG15 dataset.}
\label{tab:snr_sigma}
\setlength{\tabcolsep}{5pt}
\begin{tabular}{@{}lcccc@{}}
\hline\hline
Polarization & Tensor & Vector & Breathing & Longitudinal \\
\hline
$3\sigma$     & $4.4$ & $4.2$ & $5.4$ & $3.8$ \\
$4\sigma$     & $7.2$  & $6.8$  & $9.2$ & $5.9$  \\
$5\sigma$     & $10.8$  & $10.2$  & $14.1$  & $8.8$   \\
\hline\hline
\end{tabular}
\end{table}

To express the exact $p$-value in conventional $\sigma$ units for comparison across modes and studies, we define the equivalent Gaussian significance:
\begin{equation}
    \sigma_{\mathrm{eq}} = \Phi^{-1}\left(1 - p_I\right).
    \label{eq:sigmaeq}
\end{equation}
Numerically, one computes the eigenvalues $\lambda_{I,j}$ of $\mathbf{M}^I_{\mathrm{df}} \boldsymbol\Sigma^{H_0}$, evaluates $F_I(\hat{A}_I^2; 0)$ via characteristic-function inversion~\eqref{eq:density}, and either maps an observed $\mathrm{SNR}_I$ to its $p$-value or solves $p_I(n_{\mathrm{thr}}) = \alpha$ for a detection threshold. 
Because the null distribution is skewed, its median is nonzero and its two-sided tail probabilities are asymmetric.
Table~\ref{tab:snr_sigma} lists the SNR values required to achieve different confidence levels for frequentist statistic analysis of various polarizations.
Among the four polarizations, the breathing mode requires the highest SNR to meet the $5\sigma$ detection threshold: $\mathrm{SNR}_{\mathrm{B}}=14.1$.

\begin{figure}   
    \centering
    \includegraphics[width=0.45\textwidth]{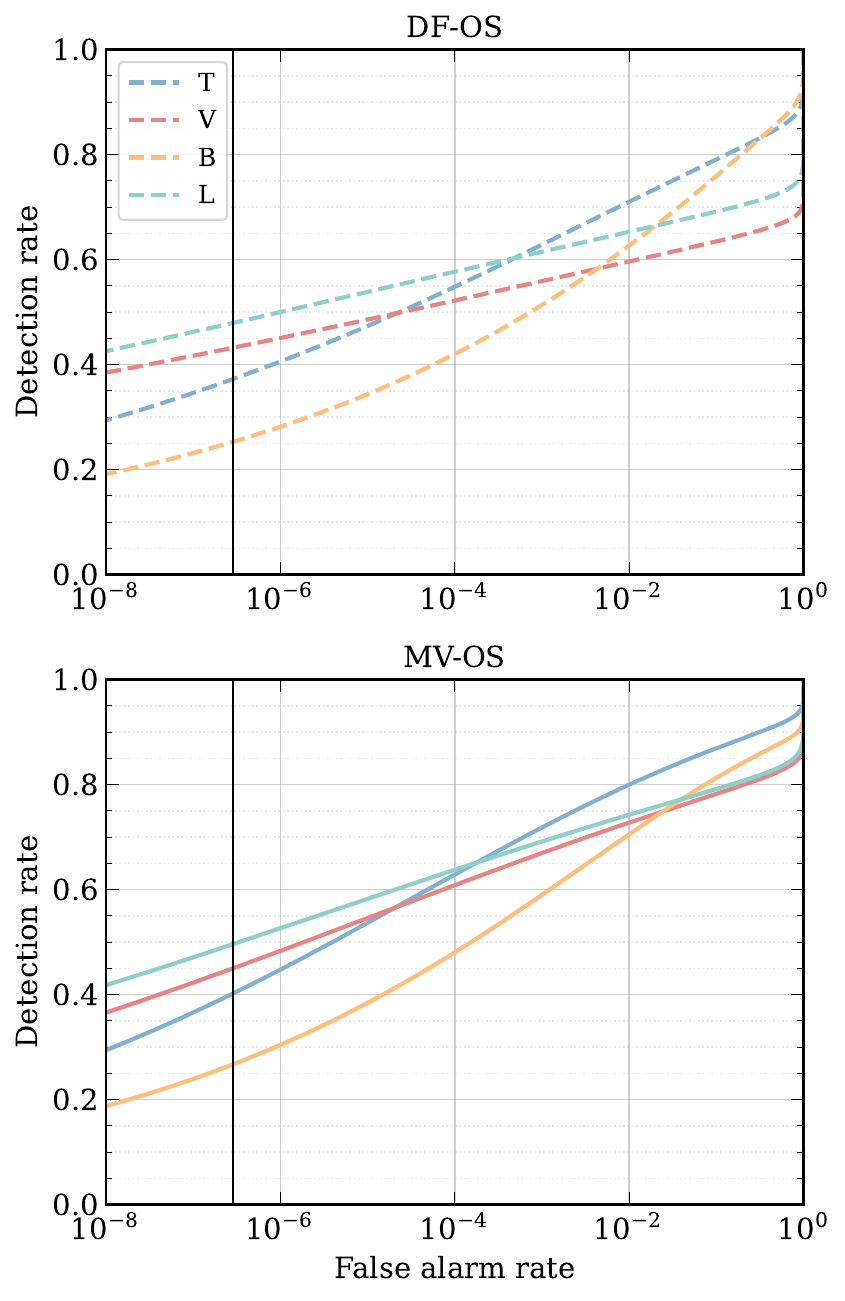}
    \caption{
    The ROC curves for the two detection statistics, derived for each polarization mode within the NG15 dataset.
    The signal for each polarization mode is set to 10 times the uncertainty of the null hypothesis: $A_I^2=10\sigma_{I,0}$.
    The top and bottom subfigures show DF-OS and MV-OS, respectively.
    }
    \label{fig:roc}
\end{figure}

The false alarm rate (FAR) is the probability that pure noise produces a statistic exceeding a chosen SNR threshold $n_{\mathrm{thr}}$:
\begin{equation}
    \mathrm{FAR} = \alpha = p_I(n_{\mathrm{thr}}).
\end{equation}
A common convention adopts the Gaussian $5\sigma$ false alarm probability $\alpha_0 = 2.87 \times 10^{-7}$ as the detection threshold, claiming a detection only when $p_I < \alpha_0$. 
The SNR values required for $5\sigma$-confidence detection for each polarization can be seen in Table~\ref{tab:snr_sigma}.
We now re-examine the signals in NG15 that are potentially indicative of breathing polarization.
The SNRs for the tensor mode and the breathing mode are approximately 5.0 and 4.6, respectively~\cite{2024ApJL_ST_SGWB_NG15,2025prd_optstat_Hu}, which actually correspond to significances of $3.2\sigma$ and $2.8\sigma$, respectively.
In fact, the statistical significance of the NG15 data is not high when explained using the breathing mode signal.

The detection rate (DR) is the probability that the statistic exceeds the threshold $n_{\mathrm{thr}}\sigma_{I,0}$ given a true signal amplitude $A_I^2$:
\begin{equation}
    \begin{aligned}
    \mathrm{DR}_I(n_{\mathrm{thr}})
    &= P\left(\AIdf > n_{\mathrm{thr}}\sigma_{I,0} \,\middle|\, A_I^2\right) \\
    &= 1 - F_I\left(n_{\mathrm{thr}}\sigma_{I,0}; A_I^2\right),
    \end{aligned}
    \label{eq:DR}
\end{equation}
where $F_I(\hat{A}_I^2; A_I^2)$ is the generalized chi-square CDF evaluated at signal amplitude $A_I^2$. 
Even when the expected SNR of a true signal equals the threshold $n_{\mathrm{thr}}$, intrinsic signal fluctuations cause $\mathrm{DR}_I$ to fall noticeably below unity. 
Selecting different detection thresholds results in different FAR and DR. 
In general, a lower FAR corresponds to a lower detection rate, meaning that opting for a lower false alarm rate comes at the cost of an increased probability of missing actual signals.
A $5\sigma$ confidence threshold is the usual choice.
The relationship between FAR and DR for different threshold selections is called receiver operating characteristic (ROC) curve.
The ROC curves for each polarization mode, estimated using DF-OS and MV-OS within NG15 based simulated data, are shown in the Fig.~\ref{fig:roc}.
MV-OS increases detection rate compared to traditional DF-OS.

\begin{figure}   
    \centering
    \includegraphics[width=0.45\textwidth]{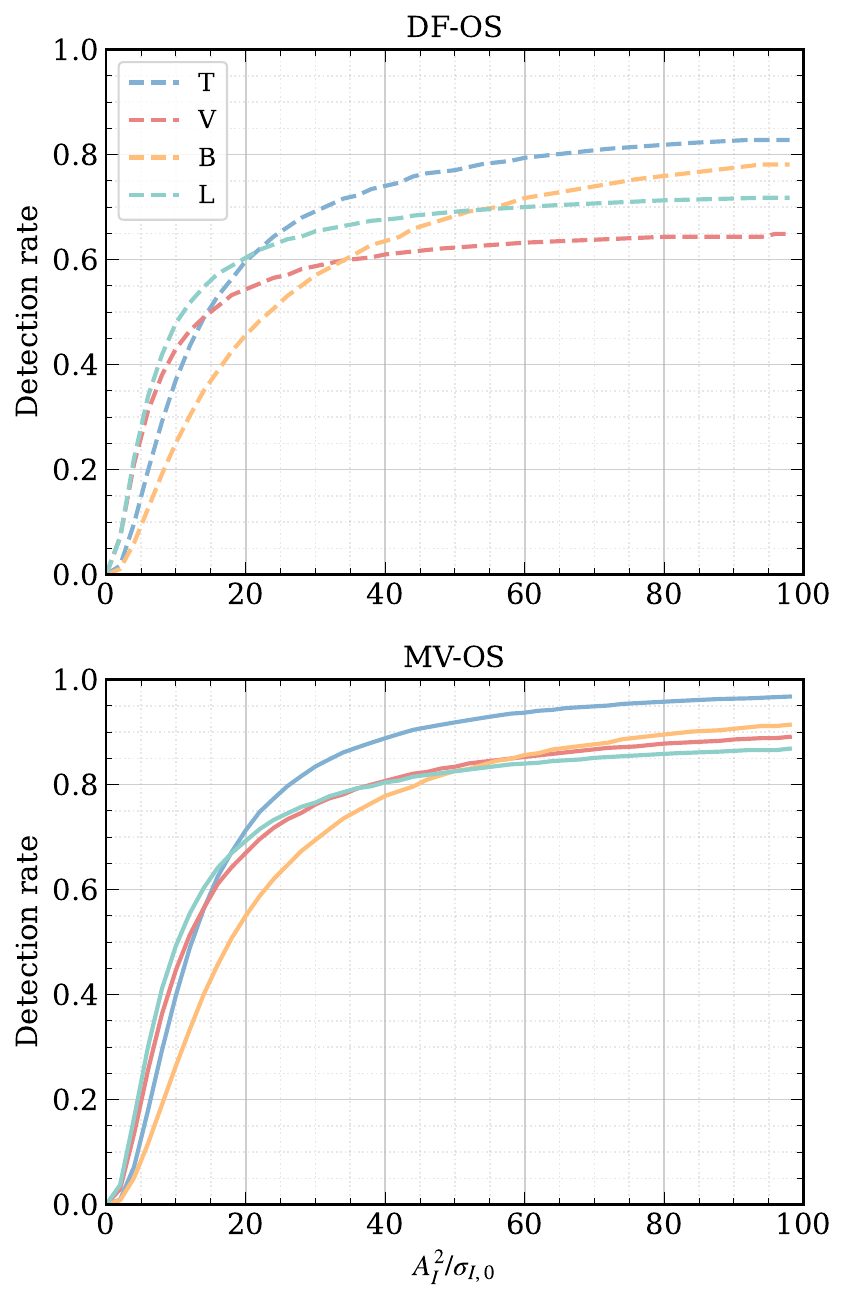}
    \caption{
    The relationship between detection rate and signal strength for different polarizations. 
    The detection threshold here is set at $5\sigma$, corresponding to a false alarm rate of $2.87 \times 10^{-7}$.
    }
    \label{fig:dr_snr}
\end{figure}

Detection rate increases smoothly as signal intensity grows, and in the strong-signal limit, should approach 1. 
However, when the impact of cosmic variance is taken into account, the distribution of the estimate itself widens as the signal becomes stronger. 
Consequently, the rate at which the detection probability approaches 1 slows down for stronger signals.
Fig.~\ref{fig:dr_snr} shows how the detection rate increases with signal strength for each polarization for simulated NG15 data.
It can be observed that MV-OS reduces the variance of the estimator, narrows the distribution, and increases the detection rate, which is particularly significant with large signals.
However, even at an SNR approaching 100, the detection rate still remains somewhat below 1.
Even in the best case, that of tensor polarization, there remains about $3\%$ probability that it cannot be detected.
This is the challenge that cosmic variance poses for signal detection, which requires longer observation times to overcome.

\section{Conclusion}
\label{sec:conclusion}

In this paper, we have investigated the exact probability distributions and frequentist statistical significance of the single-component optimal statistic for searching for alternative gravitational-wave polarizations in pulsar timing arrays. 
Because the traditional standard DF-OS neglects the covariance among cross-correlations of different pulsar pairs, its distribution broadens substantially in the presence of a strong signal, limiting its robustness.
By incorporating this inter-pair covariance, a minimum-variance optimal statistic can be constructed.
We derived the exact distributions of both DF-OS and MV-OS across all four polarization modes under both null and signal-present hypotheses, established a mode-by-mode significance calibration framework, and applied it directly to the NANOGrav 15-year dataset.

Because the OS estimators are quadratic forms in a zero-mean Gaussian residual vector, they obey generalized chi-square distributions under both the null and signal-present hypotheses. 
Under null hypotheses, DF-OS and MV-OS share identical weights and therefore follow the same generalized chi-square distribution for any given polarization.
Each polarization possesses a distinct spatial correlation pattern, which imprints mode-specific eigenvalue spectra onto the characteristic matrices $\mathbf{M}^I \boldsymbol\Sigma^{H_0}$ and leads to distinct null distributions.
In the presence of a signal, both estimators remain generalized chi-square distributed, but intrinsic stochastic fluctuations of the SGWB cause their distributions to broaden progressively as the signal amplitude increases. 
Compared with DF-OS, MV-OS downweights strongly correlated pulsar pairs, thereby reducing both variance and skewness and concentrating the distribution more tightly around the true squared amplitude.

These non-Gaussian distributional properties directly impact significance assessment and polarization identification within PTA data. 
Because the SNR associated with an OS estimator is a rescaled generalized chi-square variable whose upper tail decays exponentially as $\exp[-n\sigma_{I,0}/(2\lambda_{I,\max})]$ rather than as a Gaussian, standard normal tables substantially overestimate statistical significance at high SNR, and identical SNR values across different polarizations correspond to different $p$-values.
Exact $p$-value can be calculated by the Fourier inversion of the characteristic function of a generalized chi-squared distribution followed by numerical integration.
Calibrating the $5\sigma$ ($\mathrm{FAR} = 2.87\times 10^{-7}$) detection threshold individually for each mode on NG15 dataset yields required SNRs of $10.8$ (tensor), $10.2$ (vector), $14.1$ (breathing), and $8.8$ (longitudinal).
Re-evaluating the reported NG15 SNRs of $5.0$ for the tensor mode and $4.6$ for the breathing mode under their exact null distributions reduces their equivalent Gaussian significances to $3.2\sigma$ and $2.8\sigma$, respectively, indicating that the NG15 data do not provide strong statistical evidence for a breathing-mode signal.

The inter-pair covariance of pulsar cross-correlations gives rise to the cosmic variance of the spatial correlation curve~\cite{2023PRD_HD_var,2023PRD_HD_var_2,2026PRD_ORF_Hu}, causing the OS distribution to widen as the signal strengthens and thereby limiting the detection rate at large amplitudes for all polarizations.
Although MV-OS consistently outperforms DF-OS in detection efficiency, on the NG15 dataset a missed-detection probability of approximately $3\%$ persists even at $\mathrm{SNR} \sim 100$ for the most favorable tensor polarization. 
Overcoming this cosmic-variance floor will ultimately require longer observation baselines, over which the estimator variance decays asymptotically as $T^{-1}$. 
Furthermore, future multi-polarization searches will benefit from extending this quadratic-form framework to joint multi-component distributions that account for inter-polarization correlations.

\section*{Acknowledgments}
This work is supported by the Natural Science Foundation of China (No. 12405061, No. 12505077) and the National Key R\&D Program of China under Grant No. 2022YFC2204603.

\section*{DATA AVAILABILITY}
The NANOGrav 15-year dataset used in this work is publicly available~\cite{2023ApJL_NG15}. 
The code used to generate the simulated data and the data underlying the figures are available from the corresponding author upon reasonable request.

\appendix
\section{Decay of Variance with Observation Time}
\label{app:variance_decay}

While the mean of a quadratic cross-correlation statistic remains constant as the observation span $T$ increases, its variance decays, albeit more slowly than naive scaling might suggest. This decay arises because the variance is governed by temporal correlations between the two pulsars' data, and the fractional contribution from pairs of epochs with large time separations diminishes as $T$ grows.

We can estimate this asymptotic scaling analytically using a simplified continuous-time model in which two pulsars $a$ and $b$ are observed continuously over the same span $[-T/2, T/2]$, where all frequency integrals run over $(-\infty, \infty)$. First, consider an equal-time cross-correlation estimator:
\begin{equation}
    \hat{A}_I^2 = \mathcal{N}^{-1} \int_{-T/2}^{T/2} dt\, r_a(t) r_b(t),
\end{equation}
with normalization
\begin{equation}
    \mathcal{N} = \frac{T}{2} \int_{-\infty}^{\infty} df\, H_I(f) \Gamma^I_{ab}(f).
\end{equation}
Since $r_a(t)$ and $r_b(t)$ are real, $\Gamma^I_{ab}(-f) = \Gamma^{I*}_{ab}(f)$ and $\mathcal{N}$ is real, giving $\langle \hat{A}_I^2 \rangle = A_I^2$. Applying Wick's theorem and defining the finite-time sinc kernel $\delta_T(\Delta f) \equiv \int_{-T/2}^{T/2} dt\, e^{2\pi i \Delta f t} = \sin(\pi \Delta f T)/(\pi \Delta f)$, the variance is
\begin{widetext}
\begin{equation}
    \begin{aligned}
    \Var(\hat{A}_I^2)
    &= \mathcal{N}^{-2} \int_{-T/2}^{T/2} dt \int_{-T/2}^{T/2} dt'
    \left[ \langle r_a(t) r_a(t') \rangle \langle r_b(t) r_b(t') \rangle
    + \langle r_a(t) r_b(t') \rangle \langle r_a(t') r_b(t) \rangle \right] \\
    &= \frac{\mathcal{N}^{-2}}{4} \int_{-T/2}^{T/2} dt \int_{-T/2}^{T/2} dt'
    \int_{-\infty}^{\infty} df \int_{-\infty}^{\infty} df'\, e^{2\pi i (f-f')(t-t')}
    \Big[\Gamma^I_{ab}(f)\Gamma^I_{ab}(f') P_I(f) P_I(f') \\
    &\quad + \left(\Gamma^I_{aa}(f) P_I(f) + P_a(f)\right)\left(\Gamma^I_{bb}(f') P_I(f') + P_b(f')\right)\Big] \\
    &= \frac{\mathcal{N}^{-2}}{4} \int_{-\infty}^{\infty} df \int_{-\infty}^{\infty} df'\, \delta_T^2(f-f')
    \Big[\Gamma^I_{ab}(f)\Gamma^I_{ab}(f') P_I(f) P_I(f') \\
    &\quad + \left(\Gamma^I_{aa}(f) P_I(f) + P_a(f)\right)\left(\Gamma^I_{bb}(f') P_I(f') + P_b(f')\right)\Big],
    \end{aligned}
\end{equation}
where $P_a(f)$ and $P_b(f)$ denote the intrinsic noise PSDs of pulsars $a$ and $b$, respectively. In the short-observation limit ($fT \ll 1$), $\delta_T(f-f') \sim T$ and $\mathcal{N} \sim T$, so $\mathcal{N}^{-2}\delta_T^2 \sim T^0$ and the variance is independent of $T$. In the long-observation limit ($fT \gg 1$), $\delta_T^2(f-f') \sim T\delta(f-f')$ while $\mathcal{N} \sim T$, so the variance decays as $\Var(\hat{A}_I^2) \sim T^{-1}$.

To model the frequency-weighted optimal statistic more realistically, consider the two-time filtered estimator
\begin{equation}
    \hat{A}_I^2 = \mathcal{N}^{-1} \int_{-T/2}^{T/2} dt \int_{-T/2}^{T/2} dt'\, r_a(t) r_b(t') Q(t-t'),
\end{equation}
where the filter kernel is $Q(t-t') = \int_{-\infty}^{\infty} df\, e^{2\pi i f(t-t')} \Gamma^I_{ab}(f) H_I(f)$. Its expectation value is
\begin{equation}
    \begin{aligned}
    \langle \hat{A}_I^2 \rangle
    &= A_I^2 \frac{\mathcal{N}^{-1}}{2} \int_{-T/2}^{T/2} dt \int_{-T/2}^{T/2} dt'
    \int_{-\infty}^{\infty} df \int_{-\infty}^{\infty} df'\, e^{2\pi i (f-f')(t-t')}
    \Gamma^I_{ab}(f) H_I(f) \Gamma^{I*}_{ab}(f') H_I(f') \\
    &= A_I^2 \frac{\mathcal{N}^{-1}}{2} \int_{-\infty}^{\infty} df \int_{-\infty}^{\infty} df'\, \delta_T^2(f-f')
    \Gamma^I_{ab}(f) \Gamma^{I*}_{ab}(f') H_I(f) H_I(f'),
    \end{aligned}
\end{equation}
which fixes the normalization factor to
\begin{equation}
    \mathcal{N} = \frac{1}{2} \int_{-\infty}^{\infty} df \int_{-\infty}^{\infty} df'\, \delta_T^2(f-f')
    \Gamma^I_{ab}(f) \Gamma^{I*}_{ab}(f') H_I(f) H_I(f').
\end{equation}
Applying Wick's theorem once more, the variance of this filtered estimator is
\begin{equation}
    \begin{aligned}
    \Var(\hat{A}_I^2)
    &= \mathcal{N}^{-2} \int_{-T/2}^{T/2} dt_1 \int_{-T/2}^{T/2} dt_2 \int_{-T/2}^{T/2} dt_3 \int_{-T/2}^{T/2} dt_4\,
    Q(t_1-t_2) Q(t_3-t_4) \\
    &\quad \times \left[ \langle r_a(t_1) r_a(t_3) \rangle \langle r_b(t_2) r_b(t_4) \rangle
    + \langle r_a(t_1) r_b(t_4) \rangle \langle r_b(t_2) r_a(t_3) \rangle \right] \\
    &= \frac{\mathcal{N}^{-2}}{4} \int_{-T/2}^{T/2} dt_1 \int_{-T/2}^{T/2} dt_2 \int_{-T/2}^{T/2} dt_3 \int_{-T/2}^{T/2} dt_4
    \int df \int df' \int df'' \int df'''\, e^{2\pi i [f(t_1-t_2) + f'(t_3-t_4)]} \\
    &\quad \times H_I(f) H_I(f') \Gamma^I_{ab}(f) \Gamma^I_{ab}(f')
    \Big[ e^{2\pi i [f''(t_1-t_4) + f'''(t_2-t_3)]} P_I(f'') P_I(f''') \Gamma^I_{ab}(f'') \Gamma^I_{ba}(f''') \\
    &\quad + e^{2\pi i [f''(t_1-t_3) + f'''(t_2-t_4)]}
    \left(\Gamma^I_{aa}(f'') P_I(f'') + P_a(f'')\right)\left(\Gamma^I_{bb}(f''') P_I(f''') + P_b(f''')\right) \Big] \\
    &= \frac{\mathcal{N}^{-2}}{4} \int df \int df' \int df'' \int df'''\,
    H_I(f) H_I(f') \Gamma^I_{ab}(f) \Gamma^I_{ab}(f')
    \delta_T(f-f'') \delta_T(f-f''') \delta_T(f'-f''') \delta_T(f'-f'') \\
    &\quad \times \Big[ \Gamma^{I*}_{ab}(f'') \Gamma^{I*}_{ab}(f''') P_I(f'') P_I(f''')
    + \left(\Gamma^I_{aa}(f'') P_I(f'') + P_a(f'')\right)\left(\Gamma^I_{bb}(f''') P_I(f''') + P_b(f''')\right) \Big].
    \end{aligned}
\end{equation}
In the long-observation regime ($fT \gg 1$), $\mathcal{N} \sim T$ and the four-kernel product collapses three frequency integrals, scaling as $T$, so the variance again decays asymptotically as $\Var(\hat{A}_I^2) \sim T^{-1}$.
\end{widetext}

\section{Mock Data Simulation Scheme}
\label{app:simulation}

To validate the frequentist estimators and their exact generalized chi-square distributions under realistic observational conditions, we construct mock PTA datasets modeled on the NG15 public release. 
The simulation pipeline combines the real pulsar geometry, observation cadence, and noise properties of NG15 with synthetic SGWB timing residuals generated by linearly superposing discrete monochromatic plane waves across the sky.

For each of the $N_{\mathrm{psr}}$ pulsars in the array, we adopt the pulsar sky coordinates, distance $L_a$, actual TOA observation epochs $\{t_{a,i}\}_{i=1}^{N_a}$, and intrinsic noise parameters directly from the NG15 public dataset~\cite{2023ApJL_NG15}. 
Specifically, each pulsar's intrinsic noise covariance $\mathbf{P}_a \in \mathbb{R}^{N_a \times N_a}$ is constructed from its published white-noise parameters and intrinsic red-noise parameters with a power-law amplitude and spectral index. 
An independent noise realization $\mathbf{n}_a \sim \mathcal{N}(\mathbf{0}, \mathbf{P}_a)$ is drawn for each pulsar, ensuring that $\langle \mathbf{n}_a \mathbf{n}_b^T \rangle = \delta_{ab}\mathbf{P}_a$.
The element of noise matrix is 
\begin{equation}
\begin{aligned}
    \mathbf{P}_{a,ij} &= \sum_{k}^{N_f} \frac{A_a^2}{12\pi^2 f_k^3} \left(\frac{f_k}{f_{\mathrm{yr}}}\right)^{3-\gamma_a} \cos\bigl(2\pi f_k(t_{a,i}-t_{a,j})\bigr) \Delta f\\
    &+ (\mathcal{Q}_a^2+ \mathcal{F}_a^2 \sigma_i^2) \delta_{ij}.  
\end{aligned}
\end{equation}
The discrete frequencies are $f_k = k/T$ for both pulsar red noise and SGWB signal with NG15 observation time span $T$. 

To synthesize a discrete realization for an SGWB induced signal for $I$-th polarization with power-law PSD $P_I(f) = A_I^2 H_I(f)$, we discretize the sky into $N_{\mathrm{sky}}$ directions $\{\hat{n}_m\}_{m=1}^{N_{\mathrm{sky}}}$ with solid-angle elements $\Delta\Omega= 4\pi/N_{\mathrm{sky}}$, and discretize the positive frequency band into $N_f$ bins $\{f_k\}_{k=1}^{N_f}$ with bin widths $\Delta f=1/T$.

For each frequency $f_k$, sky pixel $\hat{n}_m$, and polarization $p \in I$, we draw an independent complex circularly symmetric Gaussian amplitude $h_p(f_k, \hat{n}_m)$ with zero mean and variance
\begin{equation}
    \left\langle \left|h_p(f_k, \hat{n}_m)\right|^2 \right\rangle
    = \frac{S^p_h(f_k)}{8\pi}\, \Delta f\, \Delta\Omega,
\end{equation}
where $S^p_h(f_k) = 12\pi^2 f_k^2 P_I(f_k)/\Lambda^I$. 
Enforcing the reality condition $h_p(-f_k, \hat{n}_m) = h_p^*(f_k, \hat{n}_m)$, the discrete SGWB timing-residual signal evaluated at the actual NG15 TOA epochs $t_{a,i}$ of pulsar $a$ is obtained by linear superposition:
\begin{equation}
    s_a(t_{a,i}) = 2\,\mathrm{Re}\left[ \sum_{m}^{N_{\mathrm{sky}}} \sum_{k}^{N_f} \sum_{p \in I} h_p(f_k, \hat{n}_m) R^{p}_a(f_k, \hat{n}_m) e^{i 2\pi f_k t_{a,i}} \right],
    \label{eq:sim_discrete}
\end{equation}
where the timing-residual response function is expressed as
\begin{equation}
    \begin{aligned}
    R^{p}_a(f,\hat{n})= \frac{1}{2} \frac{1}{i 2\pi f} \frac{\hat{u}_a^i \hat{u}_a^j e_{ij}^p(\hat{n})}{1 + \hat{n}\cdot\hat{u}_a}
    \left[1 - e^{-i \frac{2\pi f L_a}{c}(1 + \hat{n}\cdot\hat{u}_a)}\right].
    \end{aligned}
    \label{eq:sim_resp}
\end{equation}

Finally, combining the synthesized SGWB signal vector $\mathbf{s}_a = \{s_a(t_{a,i})\}_{i=1}^{N_a}$ with the noise realization $\mathbf{n}_a$ yields the simulated timing residuals for each pulsar,
\begin{equation}
    \mathbf{r}_a = \mathbf{s}_a + \mathbf{n}_a, \qquad a = 1, \dots, N_{\mathrm{psr}}.
\end{equation}

\bibliography{reference}
\end{document}